\documentclass{article}

\usepackage{PRIMEarxiv}

\usepackage[utf8]{inputenc} % allow utf-8 input
\usepackage[T1]{fontenc}    % use 8-bit T1 fonts
\usepackage{hyperref}       % hyperlinks
\usepackage{url}            % simple URL typesetting
\usepackage{booktabs}       % professional-quality tables
\usepackage{amsfonts}       % blackboard math symbols
\usepackage{nicefrac}       % compact symbols for 1/2, etc.
\usepackage{microtype}      % microtypography
\usepackage{lipsum}
\usepackage{graphicx}
\graphicspath{{media/}}     % organize your images and other figures under media/ folder

\usepackage{epsfig}
\usepackage{subcaption}
\usepackage{amssymb}
\usepackage{amstext}
\usepackage{amsmath}
\usepackage{amsthm}
\usepackage{url}
\newtheorem{remark}{Remark}
\newtheorem{proposition}{Proposition}
\newtheorem{definition}{Definition}
\usepackage{multirow}
\usepackage{multicol}
\usepackage{pslatex}
\usepackage{algorithm2e}
\usepackage[bottom]{footmisc}
\usepackage{macros}
\usepackage[most]{tcolorbox}
\usepackage{xspace}
\newtcolorbox{problembox}{
    colback=gray!10,    % Light gray background
    colframe=black,     % Black border
    fonttitle=\bfseries,
    title=Problem Statement,
    boxrule=0.5pt,      % Thin border
    arc=2pt             % Slightly rounded corners
}

\usepackage{tikz}
\usetikzlibrary{fit, backgrounds, arrows.meta}
\pgfdeclarelayer{background}
\pgfsetlayers{background,main}
\usetikzlibrary{positioning, arrows.meta, shapes.geometric, calc}

\newtheorem{lemma}{Lemma}

\title{PSC: A Communication-Efficient and Scalable Decentralized Coordination Framework for Multi-Agent Systems
\thanks{A short version of this article has been accepted for publication in the $19^{\rm{th}}$ International Conference on Agents and Artificial Intelligence (ICAART) 2027, Valletta, Malta.}
}

\author{
  Amit Joshi, Bastien Maubert, and Aniello Murano \\
  Department of Electrical Engineering and Information Technology\\
  University of Naples Federico II, 80125 Naples, Italy  \\
  \texttt{\{aj25021993@gmail.com, bastien.maubert@gmail.com, aniello.murano@unina.it\}} \\
}

\begin{document}
\maketitle

\begin{abstract}
We consider the problem of multi-agent coordination in infrastructures where agents share a common pool of finite resources. Existing coordination approaches often rely on centralized methods, iterative consensus methods, or opaque learned policies, raising challenges related to scalability, communication overhead, and interpretability. To address these challenges, we propose a coordination framework, called \emph{Priority--Stress Coordination} (PSC). In PSC, each agent communicates a scalar \emph{priority signal} reflecting the urgency of its resource needs, without requiring it to disclose its internal state variables. Based on the agents' priority signals, a coordinator computes a scalar \emph{stress signal}, which the agents use together with their own priority signals to determine their resource utilization decisions. This design enables decentralized policy execution with only one round of communication. We show how PSC policies can be represented as ordered decision trees, providing an interpretable representation of the coordination mechanism. Furthermore, we show that monotone leaf assignments always exist and can be synthesized by a linear program, that guarantees by design, that the expected resource utilization never exceeds the capacity. We evaluate the approach through a case study of electric-vehicle charging. The results highlight PSC as a communication-efficient, scalable, and interpretable approach to coordination in capacity-constrained multi-agent systems.
\end{abstract}

% keywords can be removed

\section{\uppercase{Introduction}}
\label{sec:introduction}
Multi-agent systems (MAS) have emerged as a foundational paradigm for engineering decentralized, autonomous, and highly adaptive environments~\cite{ferber1999multi}. By distributing computational intelligence across networks of localized, interacting agents, MAS shifts away from rigid centralized control architectures toward systems where agents autonomously perceive, reason, and act~\cite{wooldridge2009introduction}. This paradigm has driven innovations across diverse domains, but its application to the management of critical infrastructures,where coordination is required to maintain operational stability, raises special challenges~\cite{baig2012multi}. 
There, structured coordination frameworks needs not only to harmonize conflicting agent behaviors/objectives and maximize service utility, but also to ensure safe operating boundaries of the shared environment~\cite{lesser2014challenges}.

Capacity-constrained MAS arise whenever autonomous agents share an infrastructure with finite operating limits~\cite{dorri2018multi}. In such settings, individual objectives are inherently coupled through shared resource constraints, creating a fundamental tension between local service utility and infrastructure-level safety~\cite{curt2018resilience}. While agents strive to satisfy their own demands, the collective behavior of the population must remain compatible with the operational boundaries of the underlying infrastructure. This challenge becomes increasingly pronounced in large-scale deployments, where coordination mechanisms must simultaneously address scalability, communication constraints, privacy preservation, and decision transparency~\cite{chevaleyre2006issues}. Consequently, designing coordination frameworks that simultaneously support decentralized decision making, scalable coordination, and safe infrastructure operation remains a central challenge in multi-agent systems research~\cite{lesser2014challenges,kumar2026evolving}.

Existing approaches for coordinating capacity-constrained multi-agent systems span a broad spectrum, ranging from centralized optimization~\cite{ejaz2025comprehensive} and mechanism design~\cite{gautier2023multi,heydaribeni2019distributed,tan2020mechanism} to distributed control~\cite{notarstefano2019distributed,grammatico2015decentralized,Zhao2024Distributed} and learning-based policies~\cite{aminikalibar2026learning,de2021constrained}. While these approaches can achieve effective resource utilization, they often rely on extensive information exchange, computationally intensive coordination procedures, or opaque learned decision models~\cite{ausiello2012complexity,doostmohammadian2025survey,hady2025multi}. In large-scale deployments, such requirements can create practical challenges related to communication overhead, scalability, and the exposure of private agent information~\cite{zhang2021physical}. More recently, learning-based approaches have demonstrated promising coordination capabilities; however, their decision-making processes are frequently represented by opaque models that are difficult to interpret, analyze, or formally verify~\cite{grupen2023responsible}. This lack of transparency is particularly problematic in safety-critical infrastructures, where operators must not only ensure coordination performance but also understand and validate the rationale underlying system decisions~\cite{kumar2026evolving}. Consequently, there remains a need for coordination frameworks that simultaneously promote scalability, privacy preservation, and explainability while maintaining safe infrastructure operation.

To address these challenges we introduce \emph{Priority--Stress Coordination} (PSC), a communication-efficient and scalable coordination framework for multi-agent systems. PSC enables decentralized coordination through two low-dimensional signals. Each agent computes a \emph{priority signal} that captures the urgency of its remaining resource demand relative to its available service horizon, while a coordinator aggregates these priorities into a global \emph{stress signal} that reflects anticipated infrastructure utilization. Based solely on these signals, agents select resource-utilization actions according to a stochastic coordination policy, avoiding the exchange of detailed local states, utility functions, or demand specifications.
PSC is built around a structured class of monotone stochastic policies that formalize the trade-off between individual service requirements and infrastructure protection. To obtain an interpretable realization of this policy class, we introduce a lexicographic decision-tree representation whose leaf-node probability distributions determine agent actions. We further provide a leaf synthesis mechanism that guarantees, by design, that the expected aggregate action always satisfies infrastructure capacity. The resulting framework combines decentralized operation, compact information exchange, and transparent decision logic, making it \textit{potentially} applicable to a broad range of shared-resource coordination problems, such as in microgrid energy management, urban traffic congestion management and network bandwidth allocation.

\subsection{Contributions}
The main contributions of this paper are summarized as follows:
\begin{enumerate}
\item We introduce \emph{Priority--Stress Coordination} (PSC), a general coordination framework for capacity-constrained MAS, based on two scalar signals, stress and priority and a decentralized stochastic policy execution with only one round of communication.
\item We define a class of \emph{monotone stochastic coordination policies} and formally characterize the coordination properties of Stress Monotonicity and Priority Monotonicity.
\item We show that monotone leaf assignments always exist and can be synthesized by a linear program that guarantees, by design, that the expected aggregate load never exceeds capacity.
\item We validate the proposed PSC framework on an electric-vehicle charging problem and evaluate its performance against pure-decentralized baselines, semi-decentralized baselines and a centralized baseline, under varying operating conditions.
\end{enumerate}

The remainder of the paper is organized as follows: Section~\ref{sec:related_work} reviews the literature and positions the proposed PSC framework;
Section~\ref{sec:problem_formulation} models the coordination problem for capacity-constrained infrastructures; Section~\ref{sec:psc_framework} presents the PSC framework and the associated policy class; Section~\ref{sec:decision_tree_realization} introduces the lexicographic decision-tree realization; Section~\ref{sec:case_study} presents the EV charging coordination as a case study, followed by concluding remarks in Section~\ref{sec:conclusion}.

\section{\uppercase{Related Work and Positioning}}
\label{sec:related_work}
Capacity-constrained coordination has traditionally been addressed through centralized optimization~\cite{ejaz2025comprehensive} and distributed resource-allocation techniques~\cite{notarstefano2019distributed}. Representative examples include optimal control-based scheduling~\cite{dolgui2019scheduling} and resource-allocation formulations~\cite{doostmohammadian2025survey} that explicitly account for shared infrastructure constraints. While such approaches can provide strong performance guarantees~\cite{dolgui2019scheduling}, they typically require detailed information regarding agent demands, preferences, or internal states, resulting in substantial communication requirements and increasing computational complexity as the number of participating agents grows~\cite{ausiello2012complexity}. Consequently, their applicability may be limited in large-scale multi-agent systems where scalability, communication efficiency, or privacy preservation are important considerations.

To alleviate these limitations, researchers have explored market-based and mechanism-design approaches~\cite{tan2020mechanism,heydaribeni2019distributed}, including auction mechanisms~\cite{gautier2023multi}, dynamic pricing schemes~\cite{valogianni2015multiagent}, and incentive-driven demand management strategies. Such methods distribute decision-making across the agent population and often improve scalability by allowing agents to respond autonomously to economic signals. However, their effectiveness frequently depends on carefully designed incentives~\cite{curry2024automated}, equilibrium assumptions~\cite{grammatico2015decentralized}, and extensive parameter tuning. Moreover, agents may still be required to reveal information regarding valuations, preferences, or anticipated resource requirements, which can raise privacy concerns in certain applications.

More recently, learning-based coordination approaches, particularly multi-agent reinforcement learning (MARL), have attracted considerable attention~\cite{zhang2021multi}. These methods enable agents to learn coordination strategies directly from interaction data and have demonstrated promising results in distributed control, resource allocation~\cite{hady2025multi}, and infrastructure management problems~\cite{de2021constrained}. However, the resulting policies are commonly represented through high-dimensional function approximators whose behavior is difficult to interpret, analyze, or formally verify~\cite{grupen2023responsible}. This lack of transparency presents a challenge in safety-critical infrastructures, where coordination mechanisms must be understandable to human operators and amenable to formal validation~\cite{nourzad2025dr}.

Parallel to these developments, growing interest has emerged in explainable and verifiable AI techniques~\cite{Bandara2025Towards}. Existing efforts have explored interpretable policy representations~\cite{bastani2018verifiable}, symbolic decision rules, and decision-tree-based models to improve transparency and accountability~\cite{milani2022maviper}. While these approaches improve transparency, they are typically developed for supervised-learning or reinforcement-learning settings (explaining decisions post-hoc) and do not directly address the problem of coordinating large populations of autonomous agents under shared capacity constraints. This motivates the need for coordination mechanisms that are simultaneously scalable, privacy-preserving, and structurally interpretable~\cite{chen2025making}. This is what we propose to do in this work.

\section{\uppercase{Problem formulation}}
\label{sec:problem_formulation}
We first recall some classic notions and introduce notations: $\mathbb{R}$ and $\mathbb{R}_{+}$ denote the set of real and nonnegative real numbers, respectively. For $x\in\mathbb{R}$, $\lfloor x\rfloor$ denotes the floor value of scalar $x$.
For a given vector $y\in\mathbb{R}^{m}$, $\mathtt{min}(y)$, $\mathtt{max}(y)$, $\mathtt{mean}(y)$ and $\mathtt{std}(y)$ denote respectively, the minimum, maximum, mean and standard deviation value of the vector's components. 
A \emph{probability distribution} over a finite set $\mathcal{Z}$ is a mapping $\distrib: \mathcal{Z} \to [0,1]$ such that $\sum_{z\in \mathcal{Z}}\distrib(z)=1$, and $\distribset(\mathcal{Z})$ is the set of probability distributions over $\mathcal{Z}$. The \emph{expected value} of a distribution $\distrib\in\distribset(\mathcal{Z})$ over $\mathcal{Z}\subset \mathbb{R}$ is written $\expectedval(\distrib):=\sum_{z\in \mathcal{Z}}\distrib(z)\cdot z $.

\subsection{Setting description}
We consider a multi-agent system in which autonomous agents share a finite-capacity infrastructure (e.g., power grids, water systems, or compute clusters). Agents do not interact with the infrastructure continuously; instead, an agent $n$ becomes active when service is required, at time $t=\timeon$, and it has until time $\timeoff$ to obtain a certain amount of the resource provided by the infrastructure.

Let $\agents:=\{1,\dots,N\}$ denote the set of agents and $\mathcal{T}:=\{1,\dots,T\}$ denote the set of discrete time-instants. $\cost$ is a per-unit resource cost, that depends on time $t$, and $\capacity \in \mathbb R_+$ is the infrastructure's maximum safe operating \emph{capacity}.

\subsubsection*{Agents.} Every agent $n\in\agents$ is characterized by:
\begin{itemize}
    \item connection and disconnection times $\timeon,\timeoff\in\mathcal{T}$
    \item a \emph{resource need} $\xgoal\in\Rplus$, the total amount of resource that the agent aims at obtaining
    \item a finite set $\actions=\{u_{1},u_{2},\dots,u_{\lvert\actions\rvert}\}\subset [0,\overline{u}_{n}]$ of possible
(resource-utilization) \emph{actions} such that $0 = u_{1} < u_{2} <\dots < u_{\lvert \mathcal{U}_{n}\rvert}$.
\end{itemize}

An agent $n$ is \emph{active} at time $t$ if $\timeon \leq t < \timeoff$, and we let $\activeagents$ be the set of active agents at time~$t$. When active, agent $n \in \mathcal{A}^{t}$ selects a resource-utilization action $u_{n}^{t} \in \actions$.
We let $x_n^t$ denote the cumulative demand received up to time $t$, defined as follows:
\begin{equation*}
\begin{cases}
    x_n^{t} = 0 & \text{for }t=\timeon \text{, and} \\
    x_n^{t+1} = x_n^t + u_n^t & \text{for every }\timeon \leq t < \timeoff.
\end{cases}
\end{equation*}
Note that for simplicity, we assume additive resource accumulation and neglect
losses or consumption during the coordination horizon.
Each active agent pays an economic cost associated with the infrastructure utilization, expressed as
\begin{equation*}
     \costn^t = \cost u_{n}^{t},
    \label{eqn:resource_utilization_cost}
\end{equation*}
where $\cost$ is the time-dependent resource utilization cost. We call \emph{final configuration}, or \emph{outcome}, the values of the system's variables at time $t=T$.

\subsubsection*{Policies.}
A \emph{stochastic policy} for an agent $n$ is a function $\policy:\R^k\to\distribset(\actions)$ that maps a number $k$ of \emph{state variables}
 describing some aspects of the system to a probability distribution over the agent's possible actions. %A \emph{deterministic policy} is a mapping $\policy:\R^k\to\actions$. 
An agent \emph{follows} a policy $\policy$ if at ever time $t$ when the agent is active, it chooses its action based on $\policy(v_1^t,\ldots,v_k^t)$.
\begin{remark}
Note that the policies we consider are \emph{memoryless} or \emph{Markovian} in the sense that they only depend on the current state of the system.
\end{remark}

A policy $\pi$ together with values $v_1,\ldots,v_k$ for the state variables determine an expected action denoted by $\expected[\pi] (u \mid v_1,\ldots,v_k)$ and defined  as
%\bchanged{together with values $v_1,\ldots,v_k$ for the state variables determine an expected action denoted by $\expected[\pi] (u \mid v_1,\ldots,v_k)$ and defined  as}
\begin{equation}
    \expected[\pi] (u \mid v_1,\ldots,v_k)
    := \expectedval(\pi(v_1,\ldots,v_k))
    %\bchanged{\expectedval(\pi(v_1,\ldots,v_k))}
    %\sum_{u\in\mathcal{U}_{n}}
    %u\cdot\pi_n(u \mid v_1,\ldots,v_k),
    \label{eqn:expected_utilization}
\end{equation}
%where $\pi_n(u\mid v_1,\ldots,v_k)$ is a shorthand for $\pi(v_1,\ldots,v_k)(u)$, the probability assigned by $\pi_n$ to action $u\in\mathcal U_n$ in state $(v_1,\ldots,v_k)$. 
We now define the criteria that characterize a good policy.

\subsubsection*{System's objective.}
First and foremost it is crucial to ensure the system's integrity.
We model this by requiring that the aggregate infrastructure utilization of all active agents must adhere to the global capacity constraint:
\begin{equation*}
    \sum_{n \in \mathcal{A}^{t}} u_{n}^{t} \leq \capacity.
    \label{eqn:coupling_constraint}
\end{equation*}

\subsubsection*{Agents' objectives.}
In addition to this global objective, each agent has two local objectives, one more important than the other.
The main objective for an agent $n$ is to eventually obtain the amount of resource it needs, \ie
to ensure that
\begin{equation*}
    \xfinal \geq \xgoal,
    \label{eqn:demand_satisfaction}
\end{equation*}
where $\xfinal = x_n^t$ for $t=\timeoff$. Its secondary objective is to minimize its total cost, defined as

\begin{equation*}
\costfinal=\sum_{t=\timeon}^{\timeoff - 1}\costn^t.
\end{equation*}

\subsubsection*{Outcome quality.} Now we can define the \emph{quality} of a final configuration as a triple $(\valcap,\valgoal,\valcost)$ where:
\begin{align*}
  \valcap & :=
            \begin{cases}
              1 & \text{if } \sum_{n\in \activeagents} u_n^t \leq \capacity \text{ for every } 1\leq t \leq T,\\
              0 & \text{otherwise}
            \end{cases}\\
  \valgoal& := \sum_{n\in\mathcal{N}}\mathbf{1}\left\{\xfinal\geq\xgoal\right\},\\
  %\valgoal & :=
  %          \begin{cases}
  %            1 & \text{if } \xfinal \geq \xgoal \text{ for every } n\in\agents,\\
  %            0 & \text{otherwise}
  %          \end{cases}\\
  \valcost & := \frac{\sum_{n\in\agents}\costfinal}{N}
\end{align*}

So the first component $\valcap$ has value 0 if there exists a time when the infrastructure's capacity is exceeded. The second component $\valgoal$ is the number of agents meeting their demand requirement and the third component $\valcost$ is the average price paid by the agents.
\subsubsection*{Preference over outcomes}
We define a preference over the outcomes as follows: given two outcome qualities $(\valcap^a,\valgoal^a,\valcost^a)$ and $(\valcap^b,\valgoal^b,\valcost^b)$, 
we let
$(\valcap^a,\valgoal^a,\valcost^a)  \pref (\valcap^b,\valgoal^b,\valcost^b)$ if
\begin{equation}
  \begin{cases}
    \valcap^a < \valcap^b & \text{or}\\
    \valcap^a = \valcap^b \text{ and } \valgoal^a < \valgoal^b & \text{or}\\
    \valcap^a = \valcap^b \text{ and } \valgoal^a = \valgoal^b \text{ and } \valcost^a \geq \valcost^b.
  \end{cases}
  \label{eqn:lexicographic_preference}
\end{equation}

This variant of lexicographic order reflects the relative importance of the different objectives: first, ensure the infrastructure's integrity, second, meet all agents' needs, third, minimize the cost.

\subsection{Problem definition}
We  now state our main problem.
\begin{problembox}
Given a population of agents sharing a finite-capacity infrastructure, how to design coordination policies optimizing~\eqref{eqn:lexicographic_preference}, such that the policies are 
\begin{itemize}
  \item decentralized
  \item communication-efficient
  \item computationally tractable
  \item interpretable
\end{itemize}
\end{problembox}

In the next section we present our Priority-Stress Coordination Framework (PSC) as a solution to this problem.

\section{\uppercase{Priority-Stress Coordination Framework}}
\label{sec:psc_framework}
The proposed PSC framework addresses the coordination problem through low-dimensional coordination signals, i.e., an agent-level \emph{priority} and a global \emph{stress} signal. This eliminates the need to exchange full agent states or to solve complex global optimization problems at each time step.

\subsection{Architectural Overview and Information Flow}
\begin{figure}[htbp]
    \centering
    \begin{tikzpicture}[
        node distance=1.5cm,
        box/.style={draw, rectangle, rounded corners, minimum width=2.0cm, minimum height=1.0cm, align=center, thick, fill=white, font=\small},
        arrow/.style={-{Stealth}, thick}
    ]

        % Nodes - Triangular arrangement to fit two-column width
        \node[box, fill=green!10] (agent) at (-2.25, 0.8) {\textbf{Agent $n$}};
        \node[box, fill=gray!10] (coord) at (2.25, 0.8) {\textbf{Coordinator}};
        \node[box, fill=yellow!10] (policy) at (0, -1.0) {\textbf{PSC Policy}};

        % Information Flow
        % Agent to Coordinator (Horizontal top link)
        \draw[arrow] (agent.east) -- node[above, font=\scriptsize] {Communicate $p_n^t$} (coord.west);

        % Agent to Policy
        \draw[arrow] (agent.south) -- node[above right, font=\scriptsize, inner sep=2pt] {Priority $p_n^t$} (policy.north west);

        % Coordinator to Policy
        \draw[arrow] (coord.south) -- node[above left, font=\scriptsize, inner sep=2pt] {Stress $\stress^t$} (policy.north east);

        % Policy to Agent (Action) - curved path on the left
        \draw[arrow] (policy.west) to[bend left=50] node[below left, font=\scriptsize, inner sep=2pt] {Action $u_n^t$} (agent.south west);

    \end{tikzpicture}
    \caption{Information flow in the PSC framework. Each agent communicates its priority signal to the coordinator, which computes and broadcasts the infrastructure stress signal. Agents then combine their local priority and the global stress signal through the PSC policy to determine resource-utilization actions.}
    \label{fig:psc_modular_logic}
\end{figure}
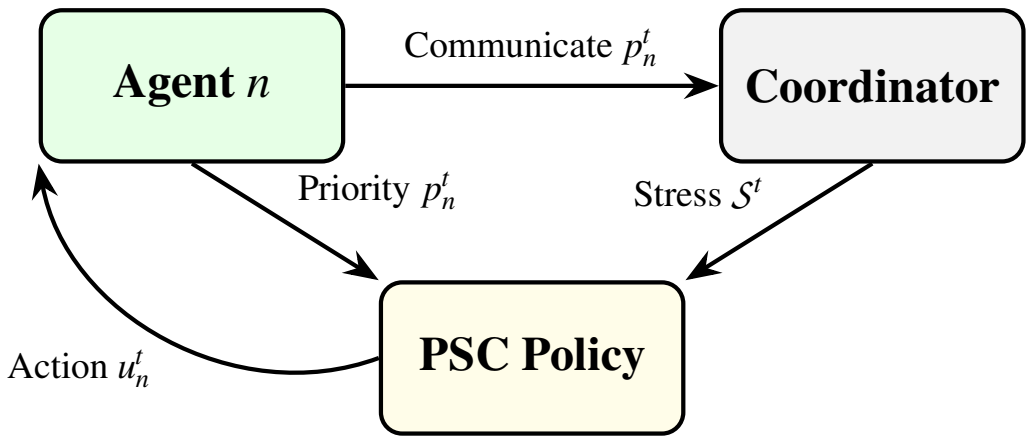

The modular information flow of the PSC framework is illustrated in Fig.~\ref{fig:psc_modular_logic}. At each discrete time step $t \in \mathcal{T}$, each active agent $n\in\mathcal{A}^{t}$ evaluates locally its demand urgency, which is reflective of how much it should be prioritized and communicates it to the central coordinator.

Thereafter, the coordinator collects the priorities of all active agents, aggregates them with respect to the infrastructure capacity, and broadcasts the resulting global stress signal to the population. Finally, each agent combines its local priority signal and the broadcast stress signal through the PSC policy to determine its resource-utilization action.
\begin{proposition}[Linear Communication Complexity]
\label{prop:linear_communication}
At each coordination interval $t$, the communication volume of PSC scales linearly with the number of active agents, i.e., $\mathcal{O}(|\mathcal{A}^{t}|)$.
\end{proposition}
\begin{proof}
Each active agent $n \in \mathcal{A}^{t}$ transmits a scalar priority signal $p_n^t$ to the coordinator. The coordinator then broadcasts a scalar stress signal $\stress^t$ to the active population. The total communication volume per coordination interval is thus proportional to $|\mathcal{A}^{t}|$, yielding communication complexity $\mathcal{O}(|\mathcal{A}^{t}|)$.
\end{proof}

\subsection{Coordination Signals}
The low dimensional coordination signals are the foundational pillars of the PSC, which are formally defined as follows:
\begin{description}
    \item[Priority signal:] Each active agent $n \in \mathcal{A}^t$ communicates to the coordinator a signal reflective of its infrastructure requirements, called the priority signal. It can be interpreted as the average utilization rate required to achieve the cumulative demand. Formally, we define:
    \begin{equation}
        p_{n}^{t} := \frac{\max\{0,\,\xgoal-x_{n}^{t}\}}{\timeoff-t}, \quad \forall \timeon \leq t < \timeoff,
        \label{eqn:priority_signal}
    \end{equation}
    where at the final step $t = \timeoff$ the agent has disconnected, and therefore its priority is no longer evaluated.

    \item[Stress signal:] Once the coordinator collects the priority signals from all active agents, it utilizes them to estimate anticipated infrastructure stress. Formally, we define, for every $t\in \mathcal T$:
    \begin{equation}
        \stress^{t}\big(\{p_{n}^{t}\}_{n \in \mathcal{A}^{t}}\big) := \frac{\sum_{n \in \mathcal{A}^{t}} p_{n}^{t}}{\capacity},
        \label{eqn:stress_signal}
    \end{equation}
\end{description}
\begin{remark}
    The mapping in~\eqref{eqn:priority_signal} is many-to-one; multiple configurations of remaining demand and departure deadlines can yield the same priority value. Consequently, PSC reduces the amount of agent-specific information communicated to the coordinator relative to approaches that exchange full local states.
    %\bcomment{Should we mention that it helps both lower the communication complexity and increase privacy?}
\end{remark}

\begin{proposition}[Priority Escalation]
\label{prop:priority_escalation}
Let $n \in \mathcal{A}^t$ be an active agent with unmet demand ($\xgoal > x_{n}^t$). If agent $n$ receives no resource at time $t$ (i.e., $u_{n}^t = 0$), its local priority signal strictly increases at the subsequent time step, i.e., $p_{n}^{t+1} > p_{n}^t$.
\end{proposition}

\begin{proof}
Since $u_{n}^t = 0$, the agent's accumulated demand remains constant ($x_{n}^{t+1} = x_{n}^t$). Evaluating the priority signal at time $t+1<\timeoff$, yields:
\begin{equation}
    p_n^{t+1} = \frac{\xgoal- x_n^{t+1}}{\timeoff - (t+1)} = \frac{\xgoal- x_n^t}{(\timeoff - t) - 1} > \underbrace{\frac{\xgoal- x_n^t}{\timeoff - t}}_{:= p_{n}^{t}}.
\end{equation}
Thus, repeated curtailment causes an agent's priority signal to increase monotonically, ensuring that persistent unmet demand is progressively reflected in the coordination process.
\end{proof}
\begin{remark}[Stress Aggregation]
    Since the stress signal ($\stress^{t}$) is defined as the normalized aggregate priority (see~\eqref{eqn:stress_signal}), it is monotone with respect to the aggregate priority of the active population ($\sum_{n\in\mathcal{A}^{t}}p_{n}^{t}$). Consequently, any increase in aggregate priority is reflected by an increase in the stress signal.
\end{remark}

\subsection{PSC Policy}
We define a PSC policy for an agent $n$ as a policy that relies on only two variables, the priority signal and the stress signal, and satisfies the two following monotonicity properties:
\begin{definition}[PSC Policy]
A PSC policy for agent $n$ is a stochastic policy
\begin{equation*}
    \pi : \Rplus \times \Rplus \to \Delta(\mathcal{U}_n)
    \label{eqn:stochastic_policy}
  \end{equation*}
such that:
\begin{enumerate}
  \item for every $\stress\in\Rplus$,
        the mapping $p\mapsto \expected(u \mid \stress,p)$ is non-decreasing.
  \item for every $p\in\Rplus$,
        the mapping $\stress \mapsto \expected(u \mid \stress,p)$ is non-increasing.
\end{enumerate}
\label{def:PSC_policy}
\end{definition}

We call the properties expressed in points (1) and (2) \emph{Priority Monotonicity} and \emph{Stress Monotonicity}, respectively.

\begin{remark}[Implicit Feedback Mechanism]
The combination of Priority Escalation (Proposition~\ref{prop:priority_escalation}) and monotonicity requirements induces an implicit feedback mechanism. Repeated curtailment increases an agent's priority signal and, by Priority Monotonicity, increases its expected utilization. Conversely, an increase in aggregate priority raises the stress signal, which, by Stress Monotonicity, reduces expected utilization. PSC therefore balances responsiveness to underserved agents against protection of shared infrastructure capacity.
\end{remark}

\section{\uppercase{Lexicographic Decision Trees}}
\label{sec:decision_tree_realization}
The PSC framework specifies structural requirements on the policy through Priority Monotonicity and Stress Monotonicity, but does not prescribe a particular functional representation. We now present a data structure based on
lexicographic decision trees~\cite{fargier2018learning} that provides an interpretable and computationally efficient implementation of PSC policies.
In addition we establish sufficient conditions for a decision tree to represent a PSC.
\subsection{Lexicographic Decision Trees}
\label{sec:tree_structure}
\begin{figure}[h!]
    \centering
    \begin{tikzpicture}[
        % Define standard styles for nodes and edges
        node style/.style={draw, rounded corners, align=center, font=\small, inner sep=5pt, fill=white},
        edge/.style={-Latex, thick},
        edge label/.style={midway, sloped, above, font=\scriptsize, inner sep=2pt}
    ]

        % Root Node
        \node[node style] (root) at (0, 2.5) {$\stress$};

        % Level 1 Nodes (p)
        \node[node style] (sub1) at (-2.0, 1.0) {$p$};
        \node[node style] (sub2) at (2.0, 1.0) {$p$};

        % Edges from Root to Level 1
        \draw[edge] (root) -- node[edge label] {$j=1$} (sub1);
        \draw[edge] (root) -- node[edge label] {$j=2$} (sub2);

        % Level 2 Nodes (Leaves for j = 1)
        \node[node style] (l11) at (-2.6, -0.6) {$\ell_{1,1}$};
        \node[node style] (l12) at (-1.4, -0.6) {$\ell_{1,2}$};

        \draw[edge] (sub1) -- node[edge label] {$k=1$} (l11);
        \draw[edge] (sub1) -- node[edge label] {$k=2$} (l12);

        % Level 2 Nodes (Leaves for j = 2)
        \node[node style] (l21) at (1.4, -0.6) {$\ell_{2,1}$};
        \node[node style] (l22) at (2.6, -0.6) {$\ell_{2,2}$};

        \draw[edge] (sub2) -- node[edge label] {$k=1$} (l21);
        \draw[edge] (sub2) -- node[edge label] {$k=2$} (l22);

        % Background Shading and Labels using TikZ 'fit' and 'backgrounds'
        \begin{pgfonlayer}{background}
            \node[fit=(sub1.north west) (l12.south east), fill=cyan!12, rounded corners, inner sep=10pt,
                  label={[font=\footnotesize, align=center]south:High expected\\[-2pt]utilization}] {};

            \node[fit=(sub2.north east) (l21.south west), fill=red!12, rounded corners, inner sep=10pt,
                  label={[font=\footnotesize, align=center]south:Low expected\\[-2pt]utilization}] {};
        \end{pgfonlayer}

    \end{tikzpicture}
    \caption{Lexicographic decision tree structure with $J=K=2$. The shaded regions illustrate the intended monotonicity structure, whereby lower stress branches correspond to higher expected utilization, while higher priority branches correspond to higher expected utilization.}
    \label{fig:Lexicographic_tree}
\end{figure}
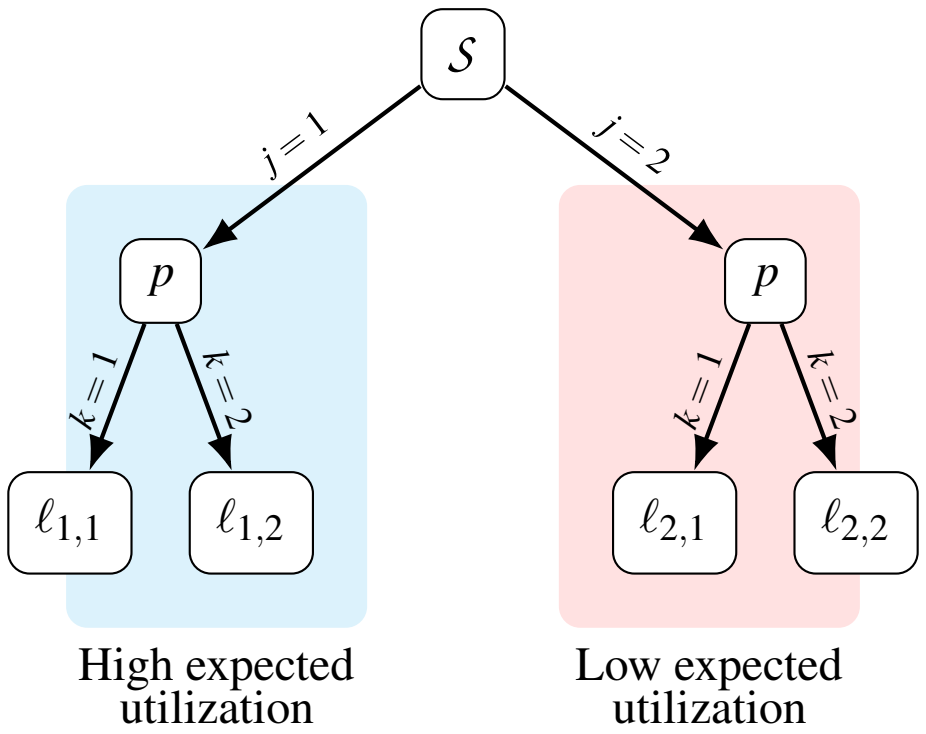

We describe how to represent a policy for an agent $n$ through a lexicographic decision tree. 
The decision trees we consider have two levels, one for each parameter of the PSC policies that we aim at representing (see Figure~\ref{fig:Lexicographic_tree}). The first level (the root's children)
represents a first level of decision based on the value of the global stress signal $\stress$, while the second level represents a second decisional step based on the value of the agent's priority signal $p$. The fact that the stress level comes first reflects the lexicographical preference, where respecting the system's capacity is more important than satisfying individual consumption objectives (see~\eqref{eqn:lexicographic_preference}).

The interval of possible values for the stress signal is partitioned into $J$ intervals, with thresholds $0<\theta_1^\stress< \ldots <\theta_{J-1}^\stress$:
%\[[0, \stress_{\text{max}}] = [0, \theta_1^\stress]\cup[\theta_1^\stress,\theta_2^\stress]\cup\ldots\cup[\theta_{J-1}^\stress,\stress_{\text{max}}]\]
\begin{equation}
    [0, \stress_{\text{max}}] = [0, \theta_1^\stress)\cup[\theta_1^\stress,\theta_2^\stress)\cup\ldots\cup[\theta_{J-1}^\stress,\stress_{\text{max}}].
    \label{eqn:partition_thresholds_STRESS}
\end{equation}
Similarly, the set of possible values for the priority signal is partitioned into $K$ intervals with thresholds $0< \theta_1^p< \ldots <\theta_{K-1}^p$:
%\[[0, p^n_{\text{max}}] = [0, \theta_1^p]\cup[\theta_1^p,\theta_2^p]\cup\ldots\cup[\theta_{K-1}^p,p^n_{\text{max}}]\]
\begin{equation}
    [0, p^n_{\text{max}}] = [0, \theta_1^p)\cup[\theta_1^p,\theta_2^p)\cup\ldots\cup[\theta_{K-1}^p,p^n_{\text{max}}]
    \label{eqn:partition_threshold_PRIORITY}
\end{equation}

Accordingly, the root has $J$ children $\node_1, \ldots, \node_J$, one for each partition of $[0, \stress_{\text{max}}]$, and each node $\node_j$ has $K$ children
$\leaf_{j,1},\ldots,\leaf_{j,K}$, one for each partition of $[0, p^n_{\text{max}}]$. Each leaf $\leaf_{j,k}$ is associated with a probability distribution $\leafdistrib\in\Delta(\actions)$ over the agent's actions.

Such a lexicographic decision tree induces a policy $\pi$ as follows: for all $\stress$ and $p$, $\pi(\stress,p)=\leafdistrib$, where $j$ and $k$ are the indexes of the partitions to which belong $\stress$ and $p$, respectively.
We write $\expected[j,k]:= \expectedval(\leafdistrib)$
%\bchanged{$\expected[j,k]:= \expectedval(\leafdistrib)$} 
for the expected action at leaf $\leaf_{j,k}$.

\begin{proposition}[Monotone Leaf Assignment]
\label{prop:monotone_leaf}
Consider a lexicographic decision tree that satisfies
\begin{align}
    \expected[j+1,k]
  &\le
    \expected[j,k],
    &&\forall j\in\{1,\ldots,J-1\},\;\forall k,
    \label{eqn:stress_leaf_cond}
    \\
   \expected[j,k+1]
    &\ge
   \expected[j,k],
    &&\forall k\in\{1,\ldots,K-1\},\;\forall j.
    \label{eqn:priority_leaf_cond}
\end{align}
Then the policy induced by the lexicographic decision tree is a PSC policy. In particular, it  satisfies Stress Monotonicity and Priority Monotonicity.
\end{proposition}

\begin{proof}
We observe that if $\stress \leq \stress'$, then the indexes $j$ and $j'$ of the partitions to which belong $\stress$ and $\stress'$ respectively satisfy $j\leq j'$, and similarly, if $p \leq p'$, the indexes $k$ and $k'$ of the partitions to which belong $p$ and $p'$ respectively satisfy $k\leq k'$. Then we get from assumption~\ref{eqn:stress_leaf_cond} that the policy induced by the tree satisfies Stress monotonicity, and from assumption~\ref{eqn:priority_leaf_cond} we obtain that it satisfies Priority Monotonicity, hence it is a PSC policy.
\end{proof}
\begin{lemma}[Mean Leaf Probability Realization]
For every $\mu\in [0, \mathtt{max}(\mathcal{U}_{n})]$ we can define a distribution $\leafdistribmean\in\Delta(\actions)$ such that $\expectedval(\leafdistribmean) = \mu$.
\label{lem:sparse_leaf_realization}
\end{lemma}
\begin{proof}
If $\mu\in\mathcal U_n$, set $\leafdistribmean(\mu)=1$. Otherwise, let $i$ be the index such that $u_{i} < \mu < u_{i+1}$ and set $\leafdistribmean(u_i) = \frac{u_{i+1}-\mu}{u_{i+1}-u_{i}}$, $\leafdistribmean(u_{i+1}) = \frac{\mu- u_{i}}{u_{i+1}-u_{i}}$, and $\leafdistribmean(u)=0$ for all other $u$.
\end{proof}
Proposition~\ref{prop:monotone_leaf} shows that monotone expected leaf actions suffice for a PSC policy, and Lemma~\ref{lem:sparse_leaf_realization} shows how to realize them as distributions over $\mathcal U_n$. However, monotonicity alone does not guarantee satisfaction of capacity constraint. For that we use the following occupancy bounds and the proposition after them.

\begin{definition}[Cumulative Occupancy Bound]
    \label{def:leaf_occupancy}
    %Given lexicographic tree dimensions $J,K>1$, partition thresholds $0<\theta_{1}^{\stress}<\ldots<\theta_{J-1}^{\stress}$ and $0 < \theta_{1}^{p}<\ldots < \theta_{K-1}^{p}$, the safe bound $\capacity$, 
    %\bchanged{For all $j,k$ such that $1\leq j \leq J$ and $1\leq k \leq K$ we define the
    %\emph{cumulative occupancy bound} $q_{j,k}$ as follows:}
    For all $j,k$ such that $1\leq j \leq J$ and $1\leq k \leq K$ we define the
    \emph{cumulative occupancy bound} $q_{j,k}$ as follows:
    \begin{equation}
        q_{j,k}:=\begin{cases} N & \text{if }k=1\ \text{or}\ j=J,\\
        \mathtt{min}\{N,\lfloor \capacity\,\theta_{j}^{\stress}/\theta^{p}_{k-1}\rfloor\} & \text{otherwise.}\end{cases}
        \label{eqn:leaf_occupancy}
    \end{equation}
\end{definition}
It is an upper bound on the number of active agents in priority bracket $k$ or higher when the stress is in bracket $j$. The cumulative occupancy bounds are subsequently used to design the leaf distributions satisfying the capacity constraint in expectation.

\begin{proposition}[Monotone leaf assignment with safety guarantee]
\label{prop:monotone_leaf_safe}
Let $J,K>1$ and $q_{j,k}$ be as in Definition~\ref{def:leaf_occupancy}. Agent $n$ has largest action $\overline u_n$;
put $\overline u:=\max_n\overline u_n$. Let $\mathcal M$ be the set of $m\in[0,1]^{J\times K}$ such that
\begin{equation}
\begin{split}
  & m_{j+1,k}\le m_{j,k}\ \ \forall j<J,\ \forall k,\\
  & m_{j,k+1}\ge m_{j,k}\ \ \forall j,\ \forall k<K,\\
  & \overline u\Big(q_{j,1}m_{j,1}+\sum_{k=2}^{K}q_{j,k}(m_{j,k}-m_{j,k-1})\Big)\le\capacity\quad\forall j.
\end{split}
\label{eqn:LP_feasibility}
\end{equation}
Then $\mathcal M$ contains an element with all entries positive; moreover, for every $m\in\mathcal M$ and agent $n$, letting  $\leafdistrib=\leafdistribmean$ with $\mu = m_{j,k}\overline u_n$ as in Lemma~\ref{lem:sparse_leaf_realization} for each $j$ and $k$ 
defines a PSC policy such that
\begin{equation}
  \mathbb E\Big(\sum_{n\in\activeagents}u^t_n\ \Big|\ \stress^t,\{p^t_n\}\Big)\le\capacity\qquad\forall t\in\mathcal T.
\end{equation}
\end{proposition}
\begin{proof}
\emph{Existence.} The constant matrix $m\equiv\min\{1,\capacity/(N\overline u)\}>0$ satisfies
\eqref{eqn:LP_feasibility}: both monotonicity conditions hold, and since $q_{j,1}=N$ and the increments vanish,
the last constraint reduces to $N\overline u\,m\le\capacity$.

%\bchanged{Now let $m\in\mathcal M$.}
\emph{Monotonicity.} Now let $m\in\mathcal M$, the expected leaf actions $\mu =m_{j,k}\overline u_n$ are nonincreasing in $j$ and nondecreasing in $k$
since $\overline u_n\ge0$; by Proposition~\ref{prop:monotone_leaf} the policy is a PSC policy and by Lemma~\ref{lem:sparse_leaf_realization}, the leaf distributions can be constructed.

\emph{Safety.} Fix $t$, let $j_t$ be the stress row of $\stress^t$, $k^t_n$ the priority bracket of active agent $n$, and
$r^t_k:=\#\{n\in\activeagents:k^t_n\ge k\}$. Priorities are nonnegative and, by definition of stress,
$\sum_np^t_n=\capacity\,\stress^t\le\capacity\,\theta^{\stress}_{j_t}$ if $j_t<J$. By the priority partition, each agent
counted in $r^t_k$ with $k\ge2$ has $p^t_n\ge\theta^p_{k-1}$, so $r^t_k\,\theta^p_{k-1}\le\capacity\,\theta^{\stress}_{j_t}$.
Together with $r^t_k\le N$, Definition~\ref{def:leaf_occupancy} gives $r^t_k\le q_{j_t,k}$ (for $k=1$ or $j_t=J$ simply
$r^t_k\le N=q_{j_t,k}$). By definition of the leaf distributions,
$\mathbb E(u^t_n\mid\stress^t,p^t_n)=m_{j_t,k^t_n}\overline u_n\le\overline u\,m_{j_t,k^t_n}$. With $m_{j,0}:=0$ write
$m_{j,k^t_n}=\sum_{k\le k^t_n}(m_{j,k}-m_{j,k-1})$; the increments are nonnegative by the second monotonicity
condition. Exchanging the order of summation and replacing $r^t_k$ by $q_{j_t,k}$,
\begin{equation*}
    \begin{split}
        \sum_nm_{j_t,k^t_n}=\sum_{k=1}^{K}r^t_k\,(m_{j_t,k}-m_{j_t,k-1})\\\le\sum_{k=1}^{K}q_{j_t,k}\,(m_{j_t,k}-m_{j_t,k-1})
    \end{split}
\end{equation*}
By linearity of expectation and the last constraint in \eqref{eqn:LP_feasibility},
$\mathbb E(\sum_nu^t_n\mid\stress^t,\{p^t_n\})\le\overline u\sum_nm_{j_t,k^t_n}\le\capacity$.
\end{proof}

\begin{remark}[Leaf design by linear programming]
\label{rem:linear_program}
Since $\mathcal{M}$ is a non-empty polytope (see Proposition~\ref{prop:monotone_leaf_safe}), the leaf target means can be selected by optimizing any linear objective over $\mathcal M$:
\begin{equation*}
    \max_{m\in\mathcal M}\ \sum_{j=1}^{J}\sum_{k=1}^{K} w_{j,k}\,m_{j,k}\qquad\text{s.t.}\qquad m_{J,K}\ge\varphi,
  \label{eqn:leaf_lp}
\end{equation*}
with weights $w_{j,k}>0$ and a starvation floor $0<\varphi\le\min\{1,\capacity/(N\overline u)\}$. The upper bound on $\varphi$ keeps the constant matrix with value $\varphi$ feasible. The weights express the relative importance of the leaves (e.g., their expected occupancy
estimated from a pilot run).
\end{remark}

\section{Case Study: Electric Vehicle Charging}
\label{sec:case_study}
We demonstrate the relevance of our framework on the Electric Vehicle charging coordination problem~\cite{joshi2025belief,valogianni2015multiagent}.

We consider $N\in \mathbb N$ Electric Vehicles (EVs) in a residential neighborhood. The EVs are the agents, who share a common distribution transformer with finite capacity. Each EV plugs in at a random time $\timeon$ and stays connected until it departs, at time $\timeoff$. While connected, each EV $n$ decides at its time $t$ how much energy to draw, by selecting a  charging action $u_{n}^t \in \mathcal{U}_{n}=\{0, \, u_{n}^{\mathtt{slow}},\,u_{n}^{\mathtt{fast}}\}$, thus increasing its level of stored energy $x_{n}^{t+1} = x_{n}^{t} + u_{n}^{t}$.
In order to avoid range-anxiety~\cite{pevec2020survey}, each EV aims at reaching a minimum charge level $\xgoal$ prior to departure. However, the collective charging $\sum_{n\in\mathcal{N}}u_{n}^{t}$ should never exceed  the transformer's capacity $\capacity$.

The design objective is to coordinate the charging of the EVs, according to the following lexicographic preference ordering (see~\eqref{eqn:lexicographic_preference}):
%\emph{1}) satisfaction of the transformer capacity constraint; \emph{2}) satisfaction of the charging level objective; \emph{3}) minimization of cost.

\begin{enumerate}
  \item satisfaction of the transformer capacity constraint,
  \item satisfaction of the charging level objective, and
  \item minimization of cost.
\end{enumerate}

\subsection{Scenario parameters}
\label{sec:EV_parameters}
We consider an \textit{hourly} sampling resolution, making $T=24$ time-instants in a day. The interval 12:00~PM -- 01:00~PM represents the initial time-instant, i.e., $t=1$; and thus $T=24$ corresponds to the  interval 11:00~PM -- 00:00~PM of the next day.

To take into account the heterogeneity of EVs's physical characteristics, for our tests we generate the maximum capacity $\xmax$ of each EV $n$ as well as its target charge level $\xgoal$ by drawing from uniform distributions. Similarly, to account for different drivers' travel patterns~\cite{bricka2024summary}, we draw $\timeon$ and $\timeoff$ from uniform distributions:

\begin{enumerate}
  \item The maximum charge follows $\xmax \sim \mathbb{U}$[20 kWh,\,24 kWh],
  \item the resource need follows $\xgoal\sim\mathbb{U}[0.55\, \xmax,\,0.6\,\xmax]$,
  \item the arrival time follows $\timeon \sim \mathbb{U}$[02:00 PM,\, 08:00 PM], and
  \item the departure time follows $\timeoff \sim\mathbb{U}$[06:00 AM ,\, 11:00 AM].
\end{enumerate}
Based on this we define the feasible charging speeds as $\mathcal{U}_{n}:=\{0,\, u_{n}^{\mathtt{slow}},\,u_{n}^{\mathtt{fast}}\}$, where $u_{n}^{\mathtt{slow}} = 0.1\,\xmax$ and $u_{n}^{\mathtt{fast}} = 0.25\,\xmax$.

Finally we set the transformer's capacity at $\capacity = 220$~kW, and we consider time-of-use electricity tariff~\cite{bean2018using}, i.e., $c^{t}\in\{c_{\mathtt{off-peak}},\,c_{\mathtt{shoulder}},\,c_{\mathtt{peak}}\}$, where $c_{\mathtt{off-peak}} = 0.152$\$/kWh from 10:00 PM to 07:00 AM; $c_{\mathtt{shoulder}} = 0.25$ \$/kWh from 07:00 AM to 02:00 PM and from 08:00 PM to 10 PM; $c_{\mathtt{peak}}=0.549$ \$/kWh from 02:00 PM to 08:00 PM.

\subsection{PSC policy configuration}
The PSC policy is implemented using the lexicographic decision-tree representation introduced in Section~\ref{sec:tree_structure}, with
$J=2$ stress branches ($\theta_{1}^{\stress}$ as the partition threshold) and $K=2$ priority branches ($\theta_{1}^{p}$ as the partition threshold). It is worth noting: for any combination of the partition thresholds, the leafs can be obtained by solving a linear program (see Remark~\ref{rem:linear_program}). 
\begin{figure}[h!]
    \centering
    \begin{subfigure}[b]{0.495\textwidth}
         \centering
         \includegraphics[width=\textwidth]{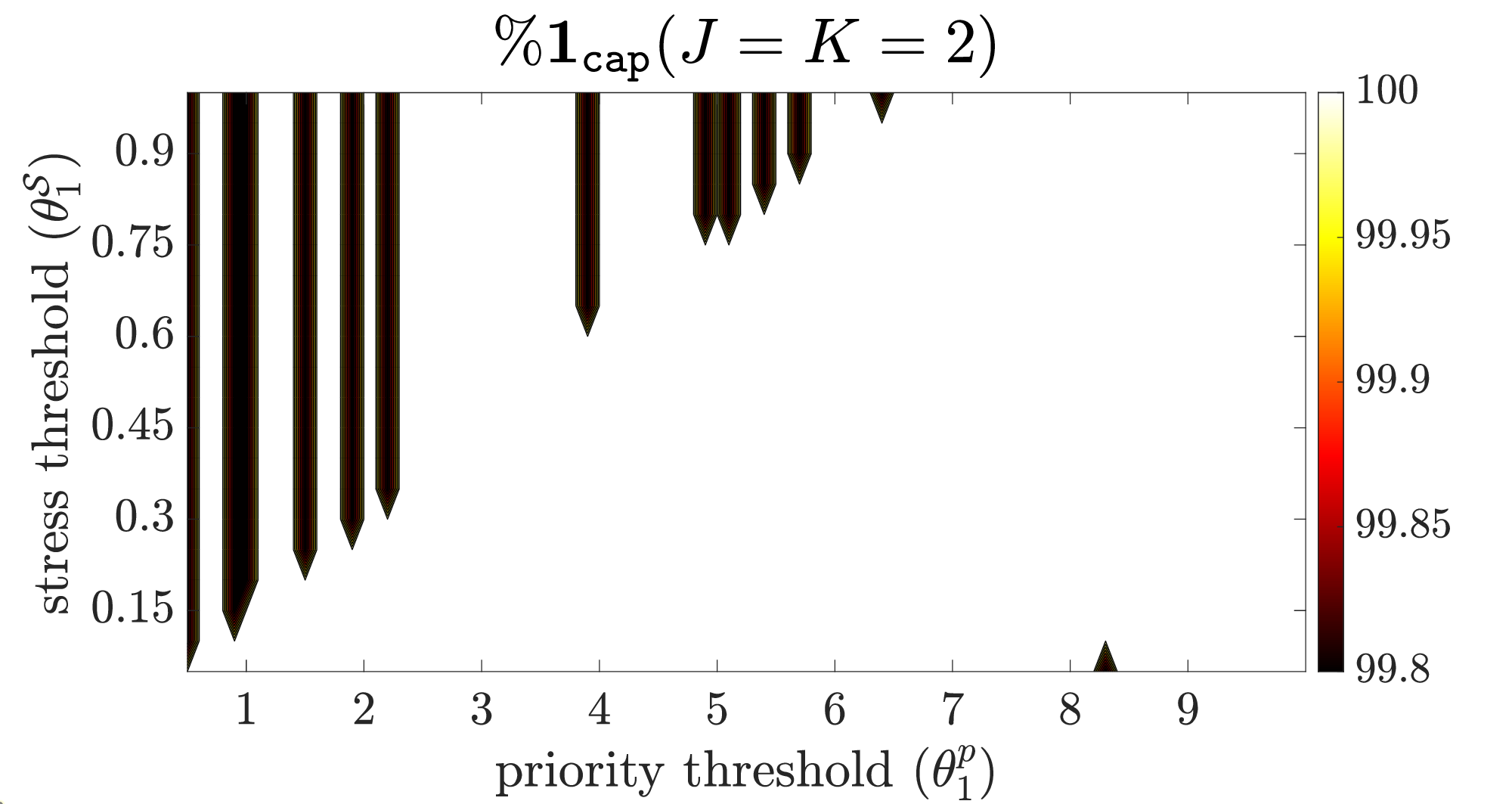}
         \caption{}
         \label{fig:KPI_PAR}
     \end{subfigure}
     \hfill
     \vspace{.1cm}
     \begin{subfigure}[b]{0.495\textwidth}
         \centering
         \includegraphics[width=\textwidth]{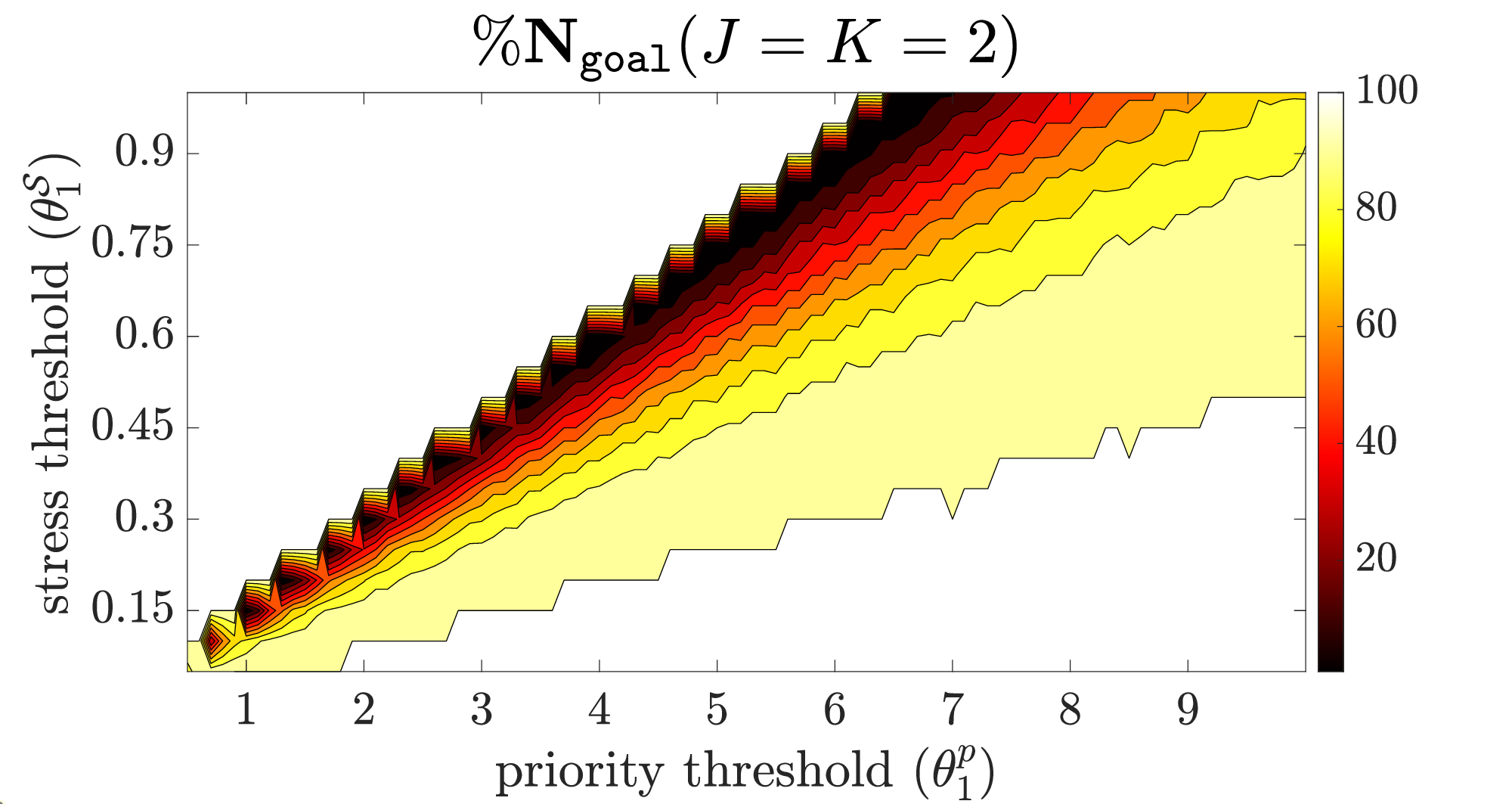}
         \caption{}
         \label{fig:KPI_VAR}
     \end{subfigure}
        \caption{Sensitivity of lexicographic ordered objectives (see~\eqref{eqn:lexicographic_preference}) to priority threshold ($\theta_1^p$) and stress threshold ($\theta_1^\stress$). All results are averaged over 500 Monte Carlo simulations.}
        \label{fig:sensitivity_analysis_PSC_threshold}
\end{figure}
Utilizing the above, we perform a sensitivity analysis of the threshold parameters, as shown in Figure~\ref{fig:sensitivity_analysis_PSC_threshold}. The key observations are: \emph{i)} the safety constraint is almost always satisfied ($\geq 99.8\%$), consistent with Proposition~\ref{prop:monotone_leaf_safe}; \emph{ii)} the average user satisfaction stays $\geq 90\%$, when the stress threshold is kept low and the priority threshold is kept high or when the stress threshold is kept high and the priority threshold is kept low or when both the thresholds are kept high, except for a valley when $\theta_{1}^{\stress}/\theta_{1}^{p}\approx 0.15$.

We select $\theta_{1}^{\stress} = 0.1$ and $\theta_{1}^{p} = 1.5$ as the partition thresholds; and thereafter solve the linear program with $w_{j,k}\equiv 1, \forall j,k$ and $\varphi\equiv 0.05$ (see Remark~\ref{rem:linear_program}). In Table~\ref{tab:leaf_probability_vectors}, we report the obtained leaf probability distribution; which works for all the agents as $\mathcal{U}_{n} = \{0,0.1,0.25\}x_{n}^{\mathtt{max}}$
\begin{table}[h!]
\centering
\caption{Safe monotone leaf assignments used in the EV charging case study.}
\label{tab:leaf_probability_vectors}
\renewcommand{\arraystretch}{1.2}
\setlength{\tabcolsep}{6pt}
\begin{tabular}{ccc}
\hline
\shortstack{Leaf\\($\leaf_{j,k}$)} & \shortstack{Monotone map\\($m_{j,k}$)} & \shortstack{Probability\\($\leafdistrib$)} \\
\hline
$\leaf_{11}$ & 0.2636 & $[0.341,\;0.659,\;0]$\\
$\leaf_{12}$ & 
1 & $[0,\;0,\;1]$ \\
$\leaf_{21}$ & 0.2636 & $[0.341,\;0.659,\;0]$\\
$\leaf_{22}$ & 0.3667 & $[0.083,\;0.917,\;0]$\\
\hline
\end{tabular}
\end{table}

\subsection{Benchmarks}
\label{sec:baselines_performance_metrics}
We compare the proposed PSC mechanism against \emph{i)} pure-decentralized baselines, which require no direct/indirect coordination mechanism; \emph{ii)} a sem-decentralized baseline, which uses an indirect coordination mechanism (coordinator broadcasts a signal and the agents choose an action, similar to PSC); and \emph{iii)} a centralized baseline where the coordinator decides on behalf of the agents and directly coordinates them. In the subsequent, we describe the baselines:
\begin{enumerate}
    \item \textbf{Goal-aware charging (GAC)}: The users start charging as soon as they arrive, with the primary objective of goal satisfaction (avoiding range anxiety~\cite{pevec2020survey}). Formally, we have
    \begin{equation*}
        u_{n}^{t} = \begin{cases}
            0, &\quad \text{if $x_{n}^{t} \geq \xgoal$},\\
            \sim \mathcal{U}_{n}, &\quad \text{otherwise}.
        \end{cases}
      \end{equation*}
    \item \textbf{Tariff-aware charging (TAC):} The users wait for low tariff hours (either $\mathtt{off-peak}$ or $\mathtt{shoulder}$), to charge their EV, reflective of prioritizing economic saving~\cite{valogianni2015multiagent}. Formally we have
    \begin{equation*}
        u_{n}^{t} = \begin{cases}
            0, &\quad \text{if $x_{n}^{t} \geq \xgoal$ or $c^{t} = c_{\mathtt{peak}}$},\\
            \sim\mathcal{U}_{n}, &\quad \text{otherwise}.
        \end{cases}
    \end{equation*}
    \item \textbf{Capacity proportional charging (CPC):} The central coordinator computes an upper bound on the feasible individual charging ($u_{\mathtt{fea}}:=\capacity/\activeagents$), which is then utilized by the users to select their charging action. Formally we have
    \begin{equation*}
        u_{n}^{t} = \begin{cases}
            0,&\quad \text{if $x_{n}^{t} \geq \xgoal$},\\
            \mathtt{max}\left\{u\in\mathcal{U}_{n}\mid u\leq u_{\mathtt{fea}}\right\},&\quad \text{otherwise}.
        \end{cases}
    \end{equation*}
    \item \textbf{Earliest deadline first (EDF):} The central coordinator sorts the active EVs, based on their departure time ($\timeoff$). Thereafter, it assigns them feasible charging, as long as the capacity constraint is not violated. Formally, we have
    \begin{equation}
        u_{n'}^{t} = \begin{cases}
            0,\\
            \mathtt{max}\left\{u\in\mathcal{U}_{n'}\mid u+\sum_{n''=1}^{n'-1}u_{n''}^{t}\leq \capacity\right\},
        \end{cases}
    \end{equation}
    where $n'\in\mathtt{sort}(\activeagents)$ denotes the index of agents, when sorted in an ascending manner on the basis of departure, i.e. $\mathtt{sort}(\activeagents)$.
\end{enumerate}
It is worth noting that \emph{i)} GAC and TAC are pure-decentralized baselines; \emph{ii)} CPC is a semi-decentralized baseline (similar to PSC); \emph{iii)} EDF is a centralized baseline.
\color{black}

\subsection{Comparative study}
\label{sec:comparative_study}
We now compare the proposed PSC mechanism against the benchmark charging strategies (see~ Section~\ref{sec:baselines_performance_metrics}). In this regard we perform Monte Carlo simulations, where for each iteration, the stochastic elements ($\xmax$, $\xgoal$, $\timeon$ and $\timeoff$) are sampled from the respective distributions.

% For the sake of completeness, we additionally consider a variant of \textbf{Benchmark A}, where the agents instead of always charging at maximum rate, select a random charging action with uniform probability, i.e., $u_{n}^{t}\in\mathcal{U}_{n}$. This may arise due to a range of factors, such as bounded rationality~\cite{simon1955behavioral} and we call this variant as \textbf{Benchmark A (random)}.

\begin{figure}[h!]
    \centering
    \includegraphics[width=\linewidth]{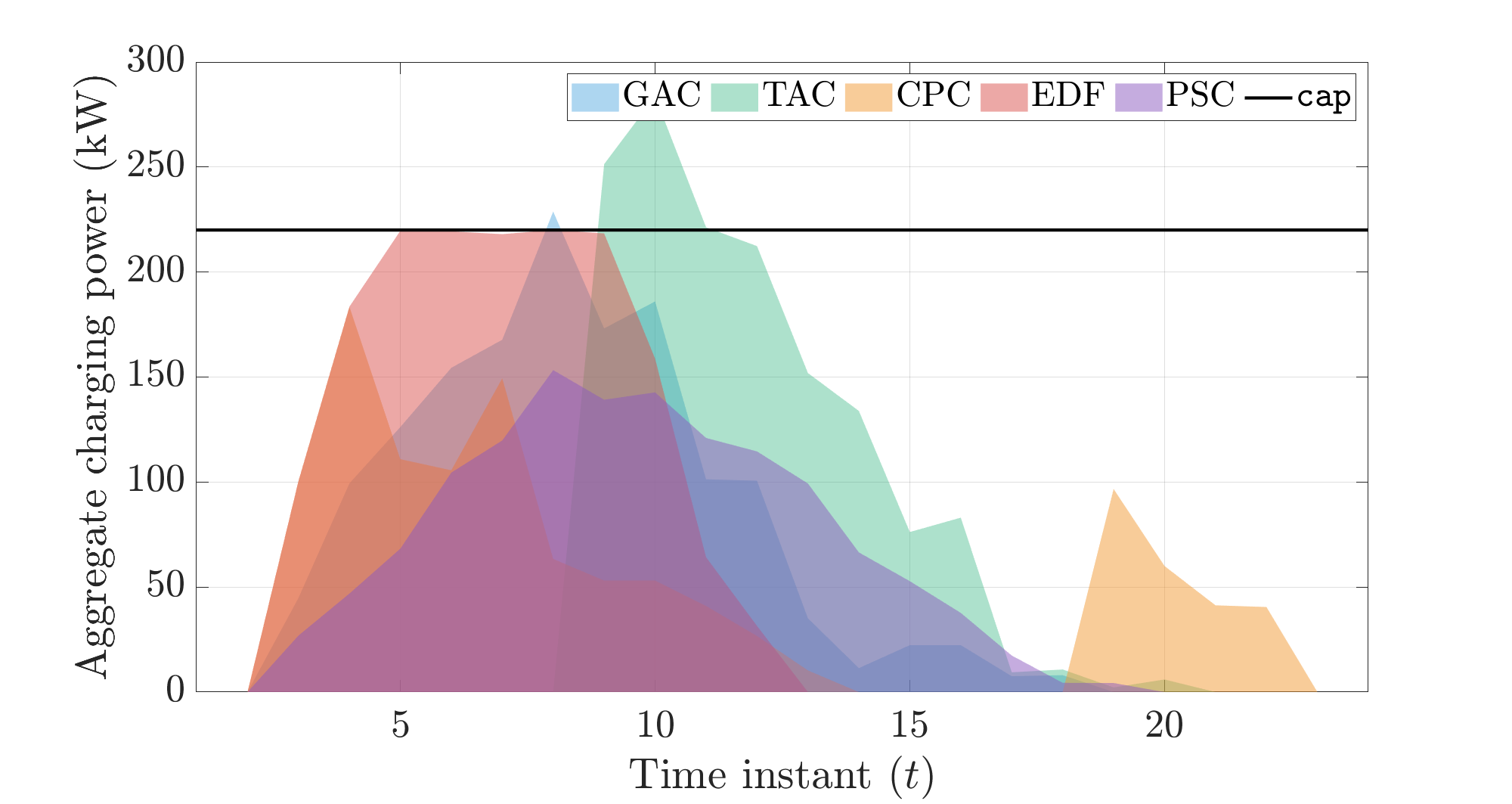}
    \caption{Comparison of aggregate charging profiles, over a random day.}
    \label{fig:comparative_analysis}
\end{figure}

In Figure~\ref{fig:comparative_analysis} we plot the charging behavior for one iteration. We observe that
GAC and TAC violate the infrastructure capacity constraint at some point; except for CPC, EDF and proposed PSC policy, where the agents distribute the charging over a longer span.
\begin{table}[h!]
  \caption{Comparative analysis of the proposed PSC framework with the benchmark charging strategies. The reported values  are averaged over $N=100$ agents, over 10000 Monte Carlo runs.}
  \centering
  \vspace{10pt}
\begin{tabular}{c||c|c|c}
\hline
Method & $\%\, \valcap$ & $\%\,\valgoal$ & $\valcost$ \\
\cline{2-4}
& $\mathtt{mean}$ & $\mathtt{mean}\pm\mathtt{std}$ & $\mathtt{mean}\pm\mathtt{std}$ \\
\hline
GAC & 47.21 & 99.80$\pm$0.45 & 5.89$\pm$0.18 \\
TAC & 0 & 98.69$\pm$1.13 & 2.76$\pm$0.04 \\
CPC & 100 & 65.69$\pm$3.51 & 4.76$\pm$0.17\\
EDF & 100 & 100$\pm$0 & 7.45$\pm$0.14\\
\textbf{PSC} & 100 & 98.08$\pm$1.37 & 4.31$\pm$0.12\\
  \hline
\end{tabular}
\label{tab:comparative_analysis}
\end{table}

\begin{figure*}[h!]
    \centering
    \begin{subfigure}[b]{0.3275\textwidth}
         \centering
         \includegraphics[width=\textwidth]{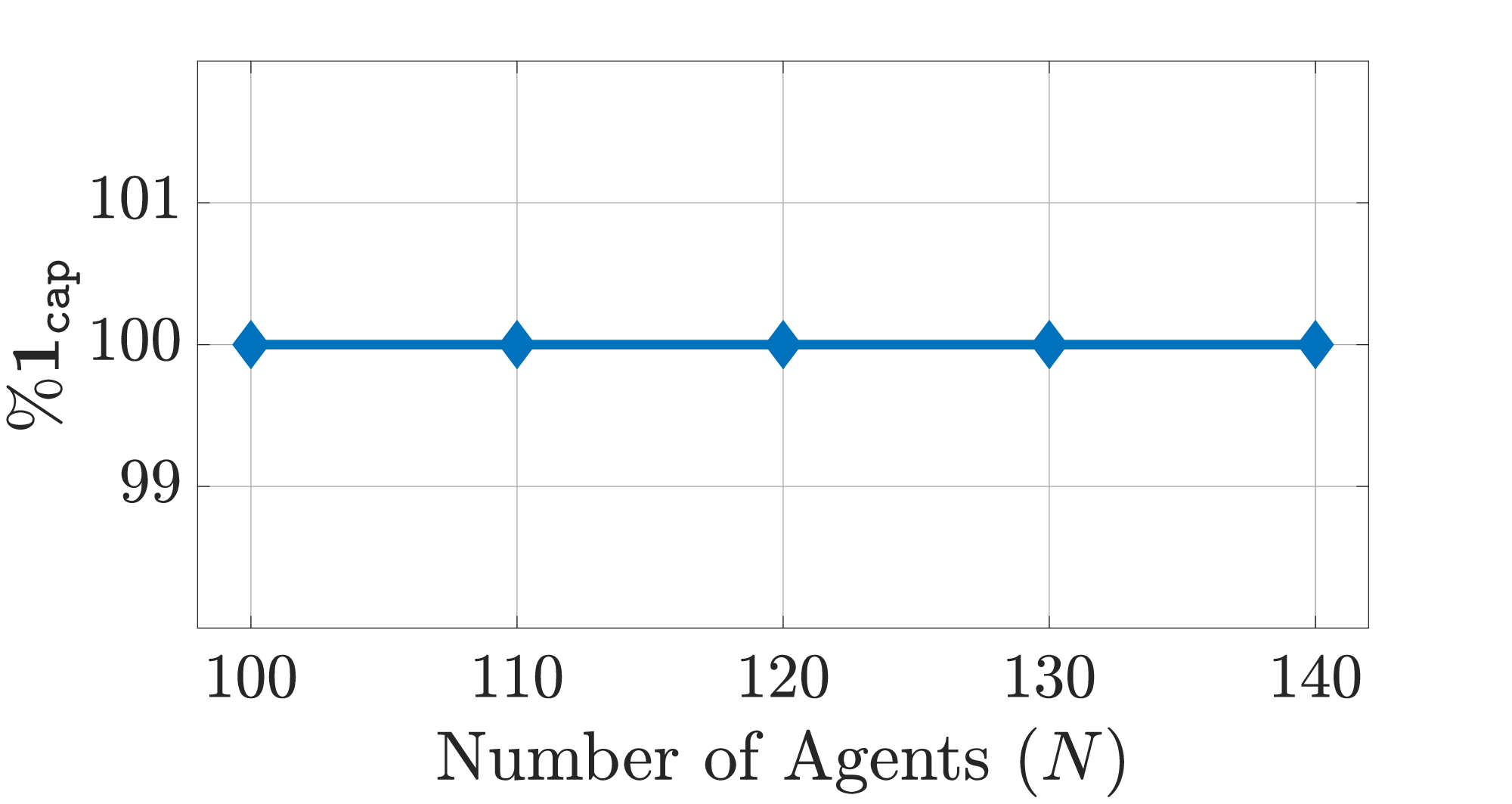}
         \caption{}
         \label{fig:KPI_PAR}
     \end{subfigure}
     \hfill
     \begin{subfigure}[b]{0.3275\textwidth}
         \centering
         \includegraphics[width=\textwidth]{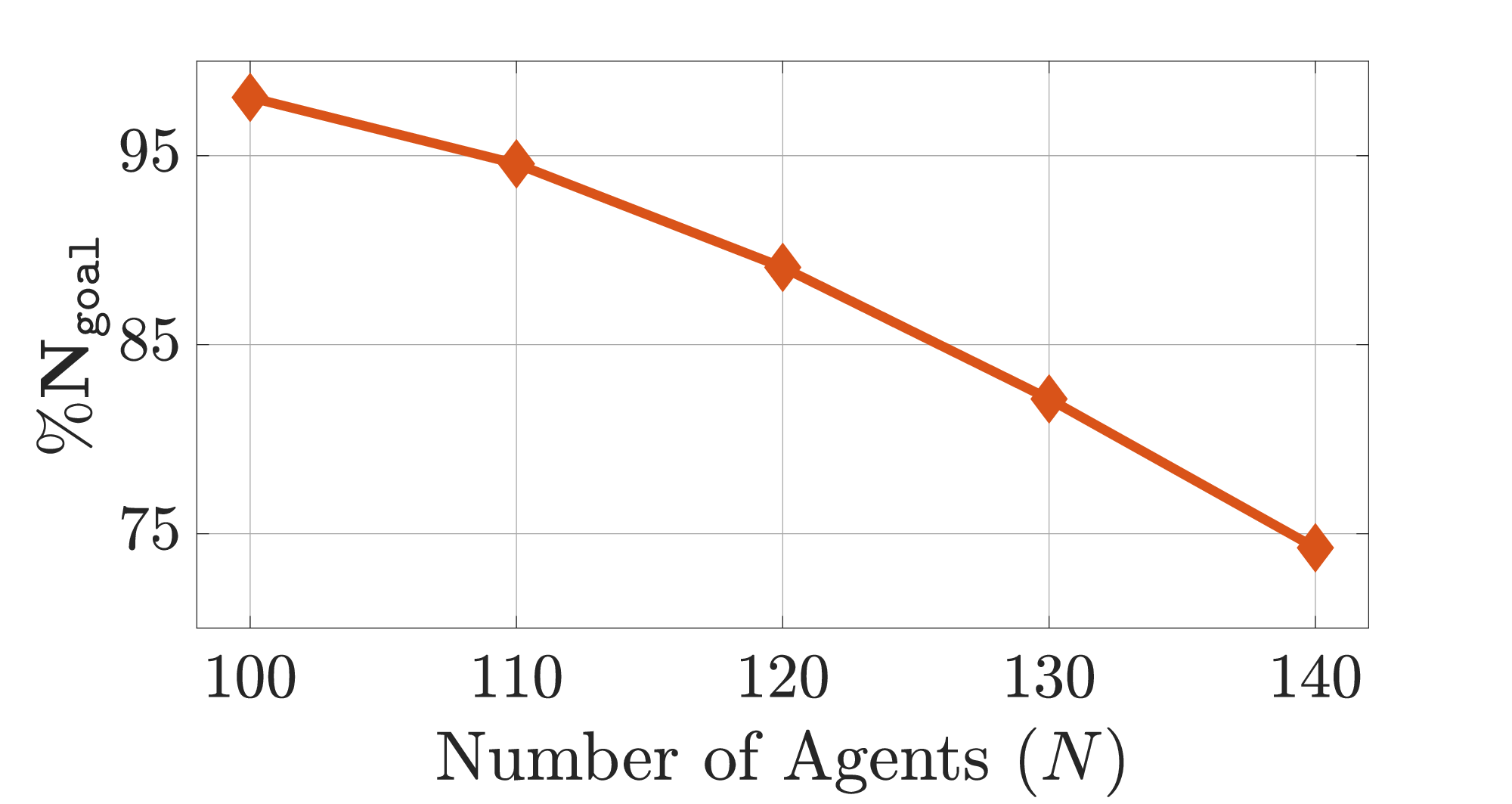}
         \caption{}
         \label{fig:KPI_VAR}
     \end{subfigure}
     \hfill
     \begin{subfigure}[b]{0.3275\textwidth}
         \centering
         \includegraphics[width=\textwidth]{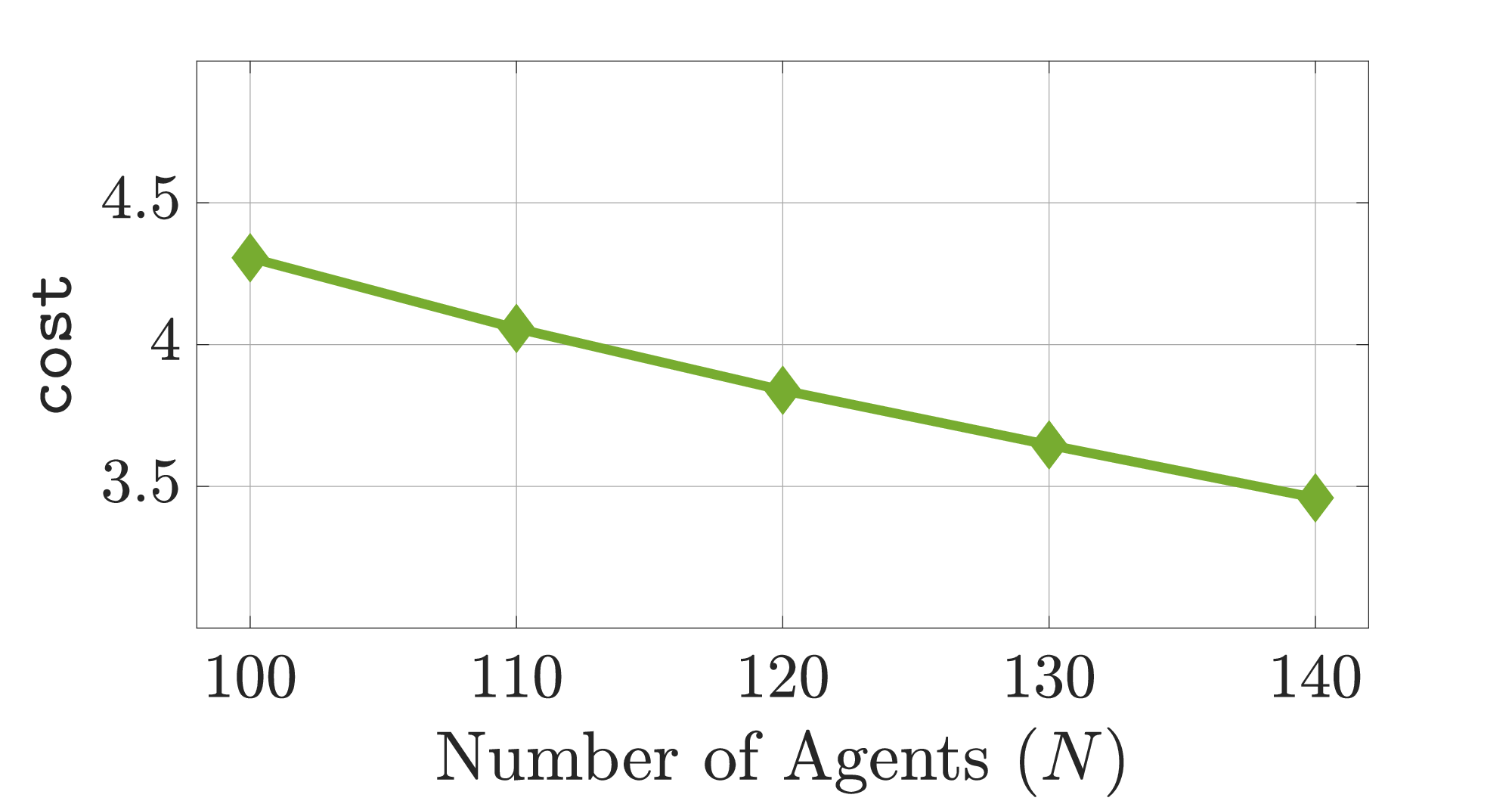}
         \caption{}
         \label{fig:KPI_VAR}
     \end{subfigure}
     \hfill
     \begin{subfigure}[b]{0.3275\textwidth}
         \centering
         \includegraphics[width=\textwidth]{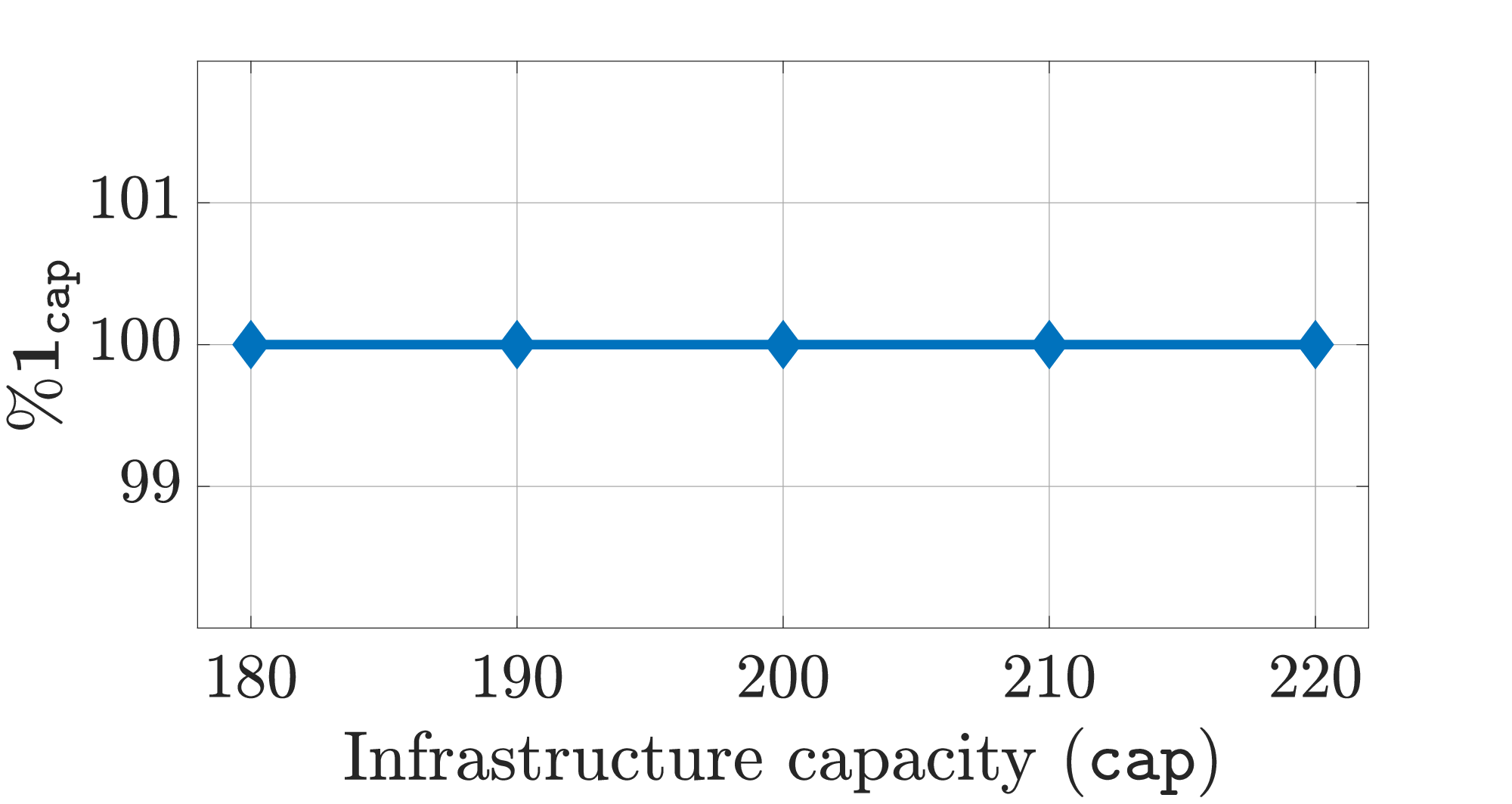}
         \caption{}
         \label{fig:KPI_PAR}
     \end{subfigure}
     \hfill
     \begin{subfigure}[b]{0.3275\textwidth}
         \centering
         \includegraphics[width=\textwidth]{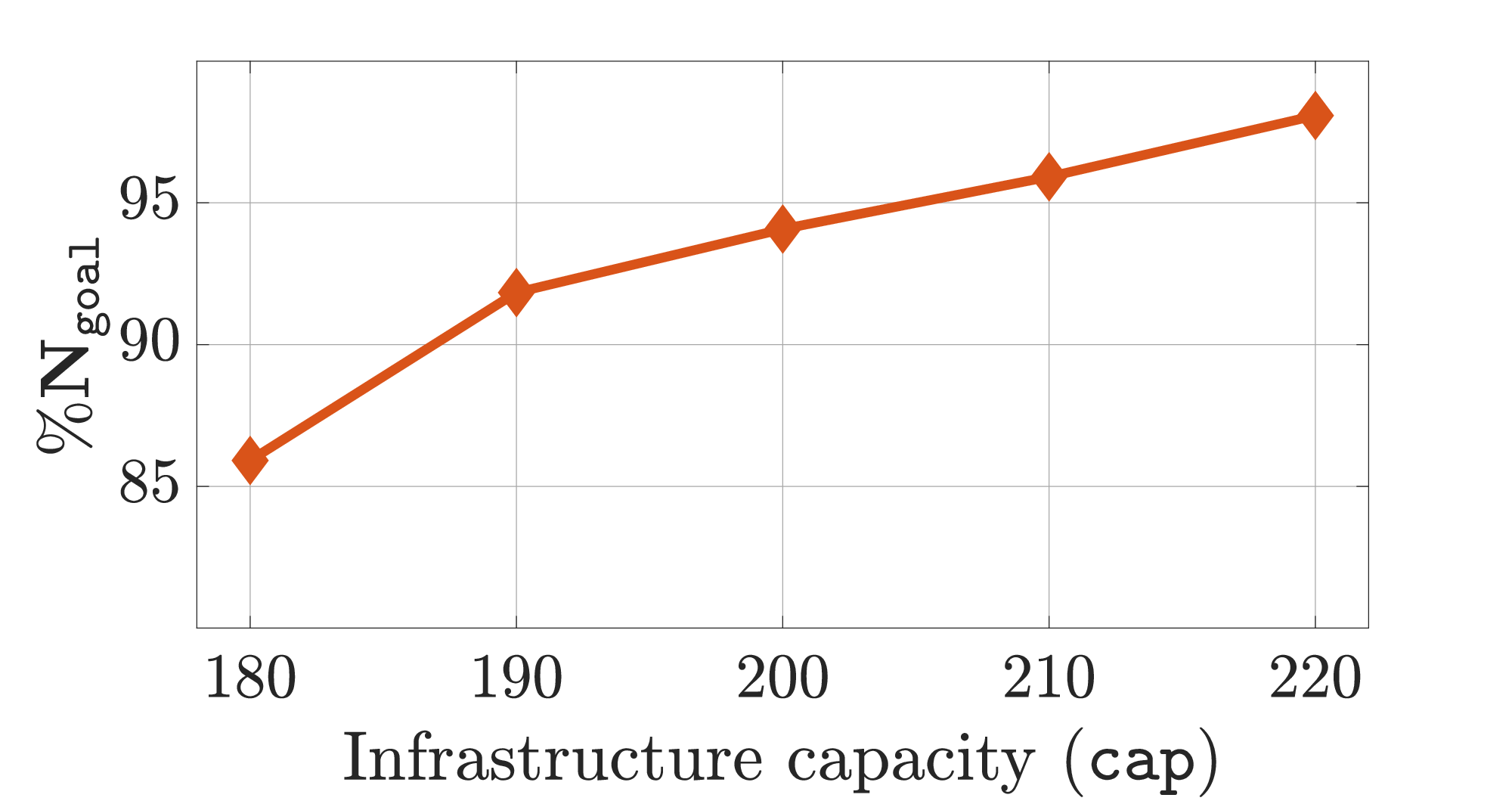}
         \caption{}
         \label{fig:KPI_VAR}
     \end{subfigure}
     \hfill
     \begin{subfigure}[b]{0.3275\textwidth}
         \centering
         \includegraphics[width=\textwidth]{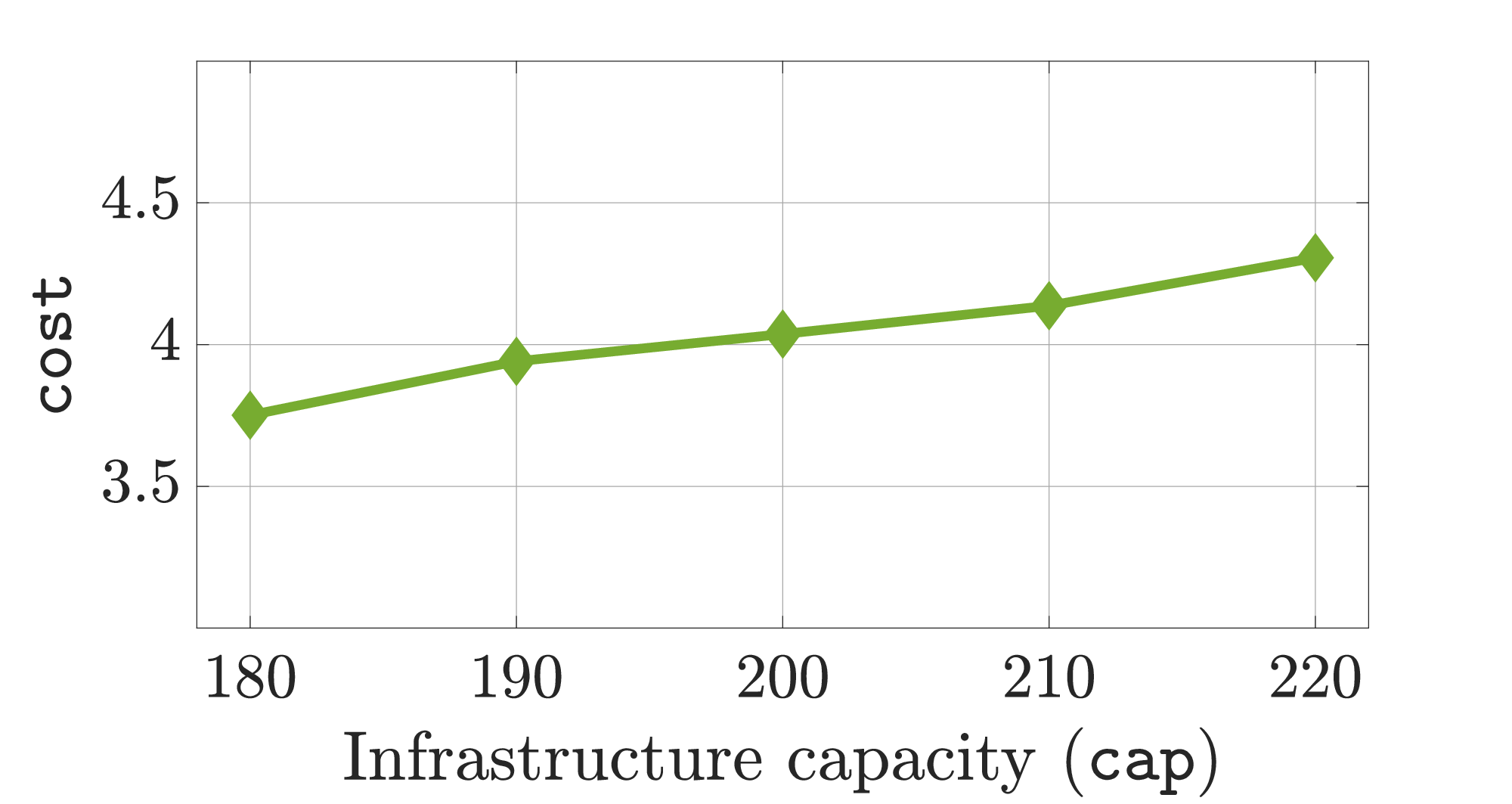}
         \caption{}
         \label{fig:KPI_VAR}
     \end{subfigure}
        \caption{Stress testing of the PSC mechanism. The top row illustrates the impact of increasing the population size for a fixed infrastructure capacity of $\capacity=220$~kW. The bottom row illustrates the impact of decreasing the infrastructure capacity for a fixed population size of $N=100$. All results are averaged over 10000 Monte Carlo simulations.}
        \label{fig:stress_testing}
\end{figure*}

In Table~\ref{tab:comparative_analysis}, we report the aggregate results over 10000 Monte Carlo runs.
The comparative results demonstrate that: 

\emph{i)} GAC frequently violates the capacity constraint as all the active EVs charge simultaneously (even though the selected charging action is random); \emph{ii)} TAC shifts the charging towards low-tariff periods and in doing so it achieves the lowest charging cost; however, it creates pronounced charging synchronization during off-peak hours, thereby always violating the capacity; \emph{iii)} CPC achieves $100\%$ satisfaction of the infrastructure capacity (thanks to the feasibility signal $u_{\mathtt{fea}}$); however as the active agents significantly increase, the feasible action goes very low, leading to a compromise in terms of the achieved range anxiety; \emph{iv)} EDF achieves the best Lexicographic preference  (see~\eqref{eqn:lexicographic_preference}), with $100\%$ satisfaction both of the infrastructure capacity constraint and the range anxiety constraint; \emph{v)} PSC achieves the second-best Lexicographic preference, with $100\%$ satisfaction of the infrastructure capacity constraint and in doing so: it manages to achieve $\approx98\%$ satisfaction of the range anxiety (marginally lower than EDF and GAC), with a small tradeoff in terms of the charging cost (only behind TAC). It is worth noting that PSC achieves an almost comparable performance to EDF, while being semi-decentralized in nature; on the contrary EDF requires a central entity who computes on behalf of everyone.

\subsection{Stress testing}
\label{sec:stress_testing}

To assess the robustness of the proposed PSC mechanism, we perform a stress testing with respect to two key system-level parameters: the population size ($N$) and the infrastructure capacity ($\capacity$). To do so, we increase the population size from $N=100$ to $N=140$, i.e., a $40\%$ increase and likewise decrease the infrastructure capacity from $\capacity=220$ to $\capacity=180$, i.e., a $18.18\%$. For each scenario, we resolve the linear program to obtain the leaf probability distribution (see Remark~\ref{rem:linear_program})

As shown in Figure~\ref{fig:stress_testing}, 
even with an increase in the population size, we maintain a $100\%$ satisfaction of the infrastructure capacity constraint (consistent with Proposition~\ref{prop:monotone_leaf_safe}). However, the charging-demand satisfaction decreases from $\approx98\%$ to $\approx 74\%$ and consequently, with overall reduced charging, the charging cost also reduces. This reflects the standard trade-off where personal user satisfaction is compromised, so as to meet the capacity infrastructure constraint for a larger population; and with the reduced user satisfaction, the cost lowers down.

The second row of Figure~\ref{fig:stress_testing} demonstrates that even on decreasing the infrastructure capacity, we maintain a $100\%$ infrastructure capacity satisfaction (see Proposition~\ref{prop:monotone_leaf_safe}). However, the trade-off is the decrease in the user satisfaction (from $\approx 98\%$ to $\approx86\%$), which eventually leads to lower economic cost.

Taken together, these results indicate that safety is ensured by monotone leaf assignment with bounded expected utilization (Proposition~\ref{prop:monotone_leaf_safe}), demonstrating that the proposed PSC mechanism is able to protect the shared infrastructure, while achieving a high level of user-satisfaction and a lower economic cost.

%\section{\uppercase{Copyright Form}}
%For the mutual benefit and protection of Authors and Publishers, it is necessary that Authors provide formal written Consent to Publish and Transfer of Copyright before publication of the Book. The signed Consent ensures that the publisher has the Author's authorization to publish the Contribution.

%The copyright form is located on the authors' reserved area.

%The form should be completed and signed by one author on behalf of all the other authors.

\section{Conclusions}
\label{sec:conclusion}
In this work we introduce \emph{Priority--Stress Coordination}, a decentralized coordination framework for capacity-constrained multi-agent systems. By abstracting agent requirements into low-dimensional priority signals and infrastructure conditions into a global stress signal, PSC enables coordinated resource utilization in a single round of communication, which scales linearly with the number of active agents.

Beyond the signaling architecture itself, PSC defines a structured class of monotone stochastic coordination policies. We showed that these policies can be realized through lexicographic decision trees and established conditions for such trees to  guarantee Stress Monotonicity and Priority Monotonicity. Consequently, PSC combines compact information exchange with interpretable policy representations that remain amenable to analysis and verification. We provided an optimization based procedure for monotone leaf assignment with safety guarantee in expectation. 

A case study involving electric-vehicle charging demonstrates that PSC achieves an almost $100\%$ infrastructure-capacity safety while maintaining a high level of charging-demand satisfaction. The accompanying stress testing further illustrate the robustness of the framework under varying population sizes and infrastructure capacities. Although demonstrated in the context of EV charging, the proposed framework is application-agnostic and can be applied to a broad class of capacity-constrained multi-agent systems in which autonomous agents compete for shared resources~\cite{joshi2026reinforcement}.

We plan to develop this framework in several directions. First, we want to validate PSC in more complex real-world settings involving dynamic operating conditions~\cite{joshi2025multi}. Second, we plan to study optimization techniques to automatically synthesize the entire tree (not just the leaf probabilities). Third, we aim to generalize the setting to arbitrary lexicographic orders, with decision trees of corresponding depth, in particular for multiple interacting resource constraints.

Finally, it would be of great interest to  integrate PSC with formal methods. Indeed PSC can be viewed through the lens of strategic reasoning in multi-agent systems~\cite{mogavero2014reasoning,jamroga2015module}: in that view the system can be modeled as a concurrent game structure, and our policies are memoryless probabilistic strategies. 
Combining PSC with formal methods could allow one to ensure, on top of the PSC lexicographic objectives, temporal properties such as safety, fairness, robustness, and liveness, and to synthesize coordination strategies with provable guarantees.

\section*{Acknowledgments}
The authors have no conflicts of interest or competing interests to declare in the context of this paper. The paper used AI tools for text correction purposes only. The work conducted for this paper was supported by Project GamEL (No. 
F53C25001420001).

%Bibliography
\bibliographystyle{unsrt}  
\bibliography{references}

\end{document}